**This manuscript has been accepted for publication in the Journal of Medical Imaging**

# ISIT-GEN: Evaluating Task-Based Generalizability of an AI-Based CT-Less Attenuation Compensation Method for Myocardial Perfusion SPECT

**Zitong Yu[a], Janice Tania[a], Richard Laforest[b], Nancy A. Obuchowski[c], Barry A. Siegel[b], Abhinav K. Jha[a,b,*]**

[a] Department of Biomedical Engineering, Washington University, St. Louis, MO, USA
[b] Mallinckrodt Institute of Radiology, Washington University, St. Louis, MO, USA
[c] Department of Quantitative Health Sciences, Cleveland Clinic, Cleveland, OH 44195, USA

**Abstract**

**Purpose:** Deep learning (DL)-based methods are showing promise in medical imaging, but clinical adoption requires evaluations of generalizability on performance in clinical tasks. A physics and DL-based transmission-less attenuation compensation (AC) method for myocardial perfusion imaging (MPI) SPECT, CTLESS, has shown promising performance on the cardiac perfusion defect-detection task in a retrospective single-center, single-vendor study. Our goal was to evaluate the generalizability of CTLESS on the cardiac perfusion defect-detection task across scanners from different vendors using a virtual imaging trial (VIT).

**Approach:** We conducted a VIT titled ISIT-GEN with the primary objective of assessing CTLESS’ non-inferiority to CTAC across scanners. The trial simulated imaging 266 clinically derived virtual patients undergoing clinical stress MPI using SPECT systems from three vendors. Projections were reconstructed using CT-based AC (CTAC), CTLESS and no AC (NAC) methods. These methods were evaluated on the cardiac perfusion defect-detection task using an anthropomorphic model observer with performance quantified using area under the receiver operating characteristic (ROC) curve (AUC). Secondary objectives included comparing patient-level interchangeability, sensitivity, and specificity across methods and scanners.

**Results:** CTLESS was statistically non-inferior to CTAC and significantly outperformed NAC on the defect-detection task across scanners in terms of AUC ($p<0.05$), meeting the primary objective. Compared with NAC, CTLESS yielded significantly higher specificity at the optimal ROC operating points across scanners ($p<0.05$) and improved patient-level interchangeability with CTAC.

**Conclusions:** Across scanners from different vendors, ISIT-GEN provided evidence of CTLESS non-inferiority to CTAC on the cardiac perfusion defect-detection task. This study demonstrates the utility of VITs for task-based evaluation of generalizability of AI-based methods in a practical, feasible, inexpensive, and safe way.

***Corresponding Author,** E-mail: a.jha@wustl.edu

## 1 Introduction

Attenuation of photons is a major image-degrading effect in single-photon emission computed tomography (SPECT). Compensating for this photon attenuation is known to improve performance on visual interpretation tasks and is a pre-requisite for quantification tasks in SPECT[1]. However, this attenuation compensation (AC) typically requires an attenuation map obtained either with a transmission source or from a separate X-ray CT scan[2, 3]. This leads to multiple challenges, including higher radiation exposure, increased costs, and potential diagnostic inaccuracies due to SPECT/CT misalignment[4, 5]. Moreover, many SPECT systems, including those in many community hospitals and nuclear-cardiology offices, lack a CT component[6]. To address this challenge, deep learning (DL)-based approaches to perform transmission-less AC have been developed[7-12]. A recent physics- and DL-based AC method for myocardial perfusion imaging (MPI) SPECT, CTLESS, has shown considerable promise. In a retrospective clinical study with data from single-vendor scanners, CTLESS yielded statistically non-inferior performance compared to a standard-of-care CT-based AC (CTAC) method and outperformed a no-AC (NAC) method on the clinically relevant task of perfusion defect detection[13]. These findings motivate further evaluation of CTLESS.

A key consideration for clinical adoption of AI methods, particularly deep learning (DL) methods, is the generalization beyond the specific data on which the methods were developed. DL imaging methods are often observed to deteriorate on external datasets[14-16]. Consequently, evaluation of the generalizability of AI algorithms is recommended[17-19]. A key aspect of this is evaluating generalizability of the method across different scanners. Variability in scanners can introduce variations in instrumentation and acquisition conditions. For example, In SPECT, scanners from different vendors may have different detector configurations, collimator designs, energy resolution, system sensitivities, and acquisition geometries[20], altering the distribution of the measured data and potentially impacting performance of AI methods. For example, Guo *et al*. identified PET scanner heterogeneity as a critical bottleneck for robust and generalizable DL-based CT-free AC[21]. Similar scanner- or vendor-associated performance variability has been reported in several imaging applications[16, 22]. Thus, for wider adoption of CTLESS, evaluation of generalizability across scanners from multiple vendors, as would be the case in multi-center studies and clinical practice, is needed.

Medical images are acquired to perform specific clinical tasks. For example, a major task for which MPI SPECT studies are acquired is detection of perfusion defects. In the context of evaluating generalizability of AI-based transmission-less AC methods, Chen *et al.* reported superior generalizability of a transfer learning-based AC method compared to a conventional U-Net as quantified using metrics that quantify visual fidelity with some reference standard[10]. While promising, as shown previously, including for MPI SPECT, evaluations based on these metrics may not reflect performance on clinical tasks[23, 24]. Thus, in this study, our goal was to assess generalizability of CTLESS to scanners from different vendors on the clinical task of perfusion defect detection.

One approach to conducting evaluations of generalizability is through clinical studies, but these can be time-consuming, expensive, and suffer from logistical and ethical challenges. More specifically, such an evaluation across scanners would ideally require imaging the same patient under identical conditions, including the same patient positioning, motion, and respiratory state, on different scanners. In addition, SPECT requires administering radiation dosage, so this would compound radiation exposure, leading to safety considerations. Further, task-based evaluations typically require ground truth, which are difficult to obtain clinically. Thus, assessing the generalizability of AI methods using clinical studies is very challenging. Another possible approach is conducting physical phantom-based studies, but these typically have limited ability to accurately represent patient physiologies and anatomies and represent the variability seen in clinical populations.

Virtual imaging trials (VITs) offer a compelling alternative to address these challenges by providing a mechanism to virtually scan the same patient across different scanners in identical conditions, and therefore, in ways that are safe, inexpensive, and less time consuming[25-27]. Further, given the availability of ground truth data, they enable rigorous task-based evaluations of generalizability. Several VITs have been conducted to assess the performance of imaging methods[24, 26, 28-33]. For example, the VICTRE study showed that such trials are capable of generating regulatory evidence for imaging technologies[28]. The ISIT-QA trial demonstrated the use of VITs to evaluate reproducibility of a physics-based imaging method across scanners on quantification tasks[29]. Further, in myocardial perfusion SPECT, the VITs and related mechanisms have been used to demonstrate the need for task-based evaluation of AI-based methods[24], showing the efficacy of a strategy to optimize acquisition protocols[32], assess different collimator configurations[30], and evaluate the impact of cardiac and respiratory motion and correct for such motions[31, 33]. These studies motivate consideration of the VIT mechanism to perform evaluation of the generalizability of AI-based imaging methods for evaluating the generalizability of CTLESS.

In this study, we conducted a VIT titled *In Silico* Imaging Trial for Generalizability (ISIT-GEN) to assess inter-scanner generalizability of CTLESS across SPECT scanners from different vendors on the clinical task of cardiac perfusion defect detection. More broadly, the study aimed to demonstrate the use of a VIT-based evaluation strategy for task-based evaluation of generalizability of AI-based methods in a practical, feasible, inexpensive, and safe way. Preliminary results of this work were presented previously[34]. The present manuscript extends that work with formal non-inferiority testing, patient-level disagreement and interchangeability analysis, sensitivity and specificity at selected ROC operating points, and fidelity-based evaluation.

# 2 Methods

## *2.1 Study Design*

ISIT-GEN was designed to evaluate the inter-scanner generalizability of an AI-based imaging method, CTLESS, on the cardiac perfusion defect-detection task across SPECT scanners from three different vendors, while capturing both patient and imaging-system variability under clinically relevant settings. A schematic overview of the trial design is shown in Fig. 1. The study design followed the RELAINCE guidelines[17].

The primary objective of ISIT-GEN was to assess whether CTLESS yielded non-inferior performance to CTAC on the task of cardiac perfusion defect-detection across three scanner systems, each from a different vendor. Secondary objectives included evaluating patient-level interchangeability of CTLESS with CTAC across scanners, comparing CTLESS with CTAC and NAC in terms of sensitivity and specificity at the optimal operating points on the receiver operating characteristic (ROC) curves, and assessing fidelity-based image quality measures across scanners.

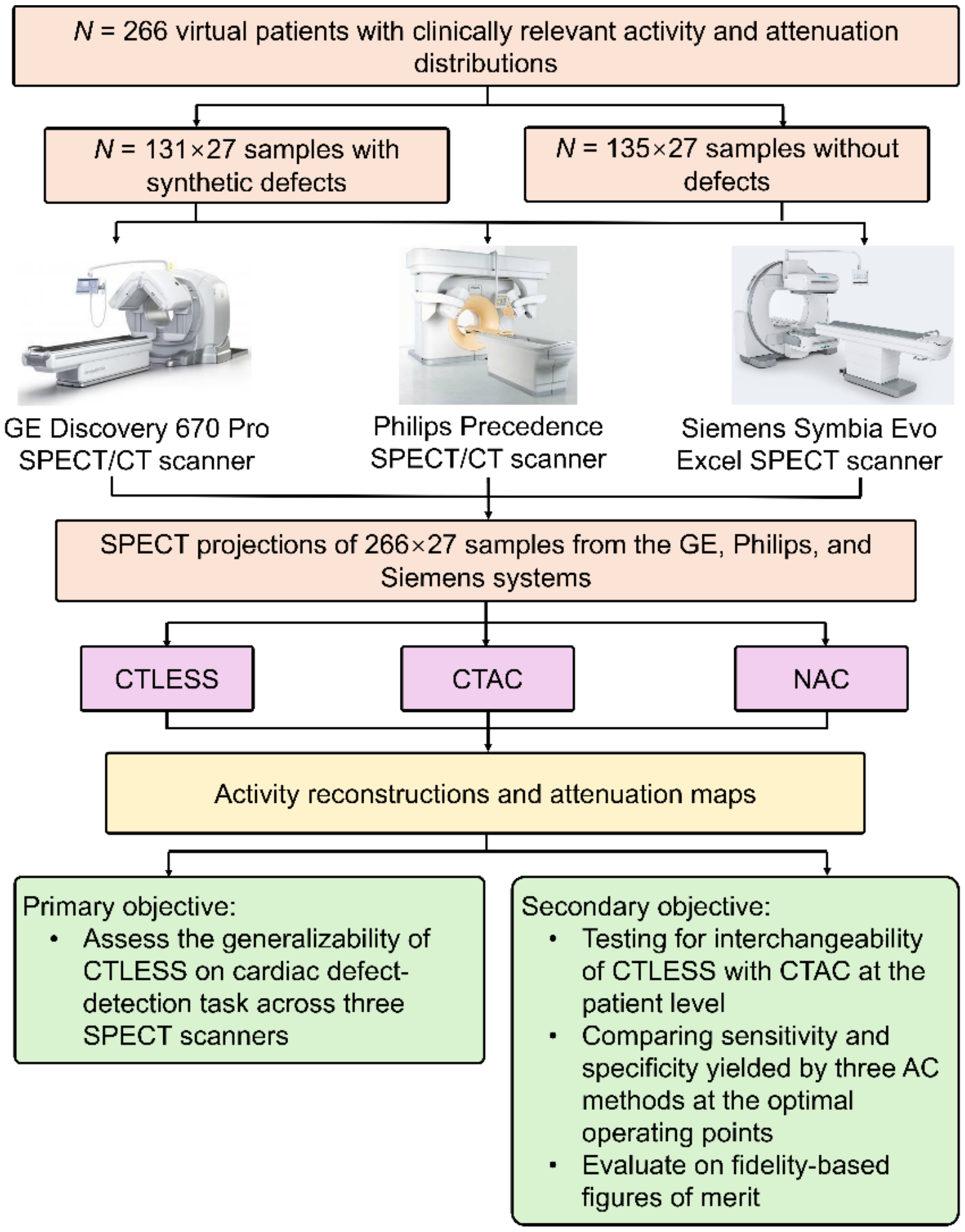

**Figure 1**. A schematic overview of the ISIT-GEN trial design. Images of SPECT systems provided courtesy of GE HealthCare (https://www.gehealthcare.com), Philips Healthcare (https://www.medical.philips.com), and Siemens Healthineers (https://www.siemens-healthineers.com).

## *2.2 Trial Population*

The procedure used to generate the trial population is illustrated in Fig. 2.

To determine the required sample size for the trial, we conducted a power analysis based on the primary objective, using data from a previous study[13]. In that study, 50 patients were used for the defect-absent population, and another 50 patients for the defect-present population. In the defect-present population, 27 samples were generated from each patient by inserting 27 types of defects with characteristics similar to those used in ISIT-GEN, as described later. In the defect-absent population, 27 samples were generated from each defect-absent patient. In total, there were 1350 defect-absent samples and 1350 defect-present samples in the previous study. The power analysis indicated that 258 patients were required to assess whether CTLESS was non-inferior to CTAC across scanners from three vendors at a significance level of 0.05 with 80% power.

Rather than relying on idealized digital phantoms, we used CT images to define the anatomical basis of $N = 266$ virtual patients. This approach allowed the simulated population to preserve realistic patient anatomy, intra-organ heterogeneity, and clinically observed anatomical variability. As per our power analysis, we collected CT images from $N = 266$ anonymized patients who underwent rest and stress MPI studies as part of an IRB-approved protocol. These images were acquired using the GE Optima 540 CT scanner integrated on GE Discovery NM/CT 670 Pro systems at 120 kVp source energy and 10 mA tube current and had a size of $128 \times 128 \times 64$ with a voxel size of 0.34 cm. Metal-object-related artifacts were found in CT images of 21 patients.

We segmented these CT images into the left ventricular (LV) wall, liver, lungs, and the remainder of the body (referred to as the background) using TotalSegmentator[35]. To realistically represent physiological variability across the population, we assigned clinically relevant activity uptake in those regions. The ratios of activity uptake in these regions were sampled from truncated normal distributions whose mean and standard deviation were estimated from a set of 34 clinical $^{99m}Tc$-sestamibi MPI studies[36]. Attenuation maps for these virtual patients were generated from the CT images, by converting the Hounsfield units to linear attenuation coefficients ($cm^{-1}$) using a bi-linear model[37].

As noted above, CTLESS was primarily evaluated on the task of cardiac perfusion defect detection in ISIT-GEN. To enable this evaluation, synthetic defects were inserted into the LV wall of N = 131 patients to generate defect-present samples with known ground truth. We designed 27 types of clinically relevant synthetic cardiac perfusion defects with three extents (30, 45, and 60 degrees around the LV wall), three severities (25%, 33%, and 50% less activity than the normal myocardium), and at three locations (anterior, inferior, and lateral walls of the LV). These defect characteristics were chosen to be similar to previous studies[38,39]. Given the limited number of CT images in the trial population, each defect was inserted into each of the N = 131 virtual patients, yielding $131 \times 27 = 3537$ samples, referred to as defect-present samples. For the remaining N = 135 virtual patients, we generated $135 \times 27 = 3645$ samples without inserted defects (referred to as defect-absent samples), although samples generated from the same virtual patients were identical. This procedure yielded a virtual trial population with clinically relevant anatomical and physiological variability.

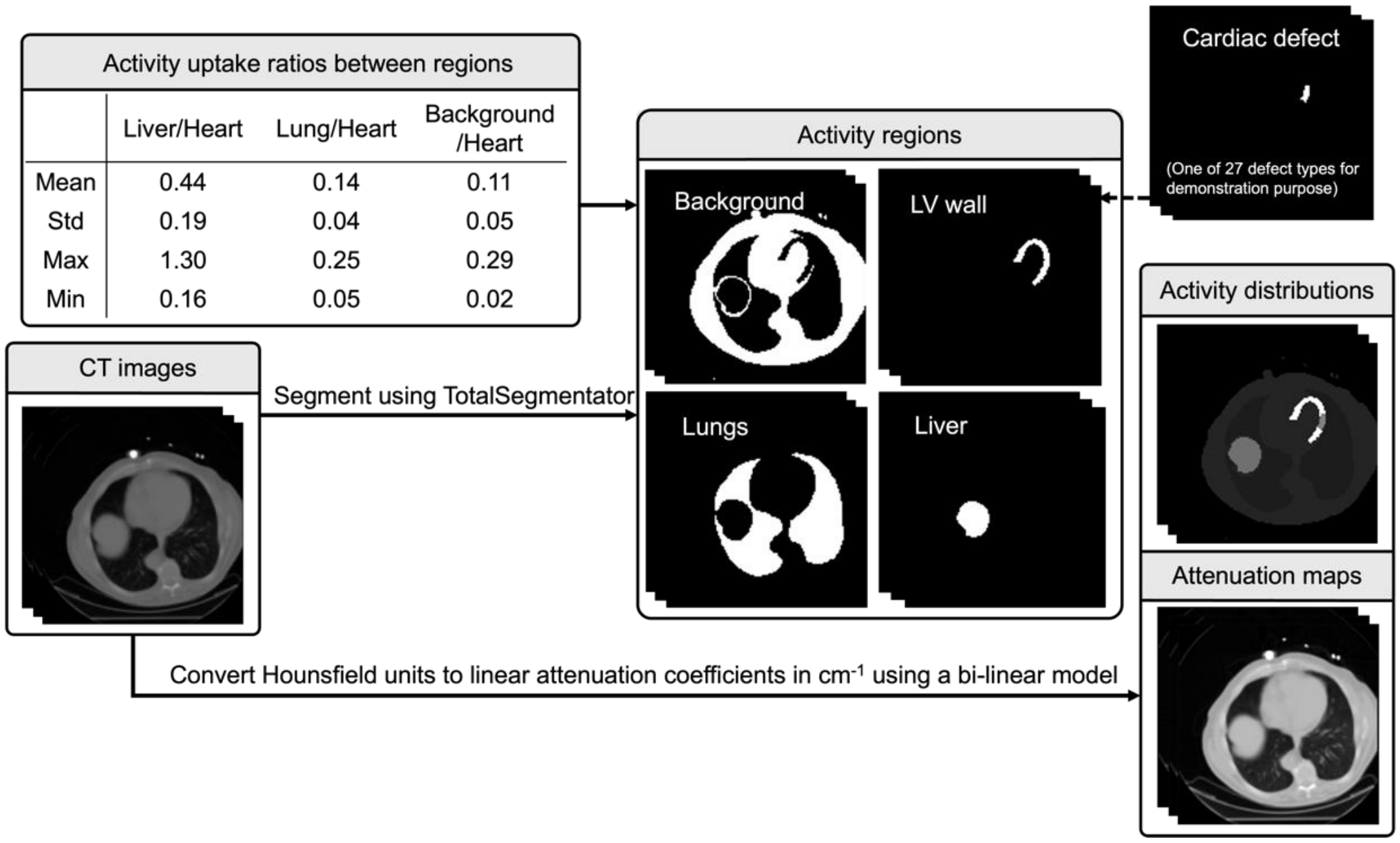

**Figure 2**. Virtual patient generation procedure.

### *2.3 Imaging Protocol*

We simulated a clinical scenario in which patients received a stress-only MPI protocol with a single intravenous 10 mCi injection of $^{99m}Tc$-sestamibi in patients weighing under 250 pounds and 12 mCi for those over 250 pounds. Following the American Society of Nuclear Cardiology (ASNC) Imaging Guidelines for SPECT[20], we selected 60 minutes post-injection as the imaging time point. Three clinical SPECT scanners were modeled, including a GE Discovery 670 Pro SPECT (GE scanner), a Philips Precedence SPECT (Philips scanner), and a Siemens Symbia Evo Excel SPECT (Siemens scanner). The GE and Philips scanners have CT components integrated on the system, and the Siemens scanner does not have a CT component. Detailed specifications of these scanners are summarized in Table 1. SPECT projections were generated using SIMIND, a Monte Carlo SPECT simulation software[40, 41]. Multiple studies have validated the accuracy of SIMIND-simulated projection with experimentally measured projections for SPECT scanners similar to the three used in ISIT-GEN[29, 42-47]. A $64 \times 64$ acquisition matrix with a pixel size of 0.68 cm was used. Projections were acquired at 30 angular positions with a right anterior oblique to left posterior oblique orbit. All patients were positioned supine, with their arms positioned above their head. We collected projections in both photopeak (126-154 keV) and scatter (114-126 keV) windows from these three scanners. As per the clinical protocol, the scanning time was adjusted to ensure that at least five-million total counts were detected from the thoracic region within the photopeak window.

**Table 1**. The acquisition parameters of GE-scanner, Philips-scanner, and Siemens-scanner

| **SPECT scanner** | GE scanner | Philips scanner | Siemens scanner |
| --- | --- | --- | --- |
| **Collimator type** | Low energy high resolution | | |
| **Collimator grid** | Parallel hole | | |
| **Type of hole** | Hexagonal | | |
| **Hole diameter (mm)** | 1.5 | 1.4 | 1.11 |
| **Hole length (mm)** | 35 | 32.8 | 24.05 |
| **Septal thickness (mm)** | 0.2 | 0.152 | 0.16 |
| **Calculated penetration (%)** | 0.3 | 1.3 | 1.5 |
| **Energy resolution (at 140 keV)** | 9.8% | 10% | 9.9% |
| **Crystal size (cm)** | 40×57×0.9525 | 52×64×0.9525 | 44.5×59.1×0.9525 |
| **Nominal field of view (mm)** | 540 | 508 | 533 |
| **Intrinsic resolution<br>(FWHM at 100 mm)** | 3.9 mm | 3.3 mm | 3.9 mm |
| **System resolution<br>(FWHM at 100 mm)** | 7.4 mm | 7.4 mm | 8.0 mm |
| **System sensitivity (at 100 mm)** | 72 cps/MBq | 109 cps/MBq | 91 cps/MBq |
| **Number of views** | 30 | | |
| **Orbit** | 180° ranging from 45° right anterior oblique to 45° left posterior oblique | | |
| **Acquisition mode** | Step and shoot | | |
| **Scatter-energy window** | 114-126 KeV | | |
| **Photopeak-energy window** | 126-154 KeV | | |

## *2.4 CTLESS Method and Comparison AC Methods*

The CTLESS method had been trained in a previously conducted retrospective study with data from $N = 508$ anonymized patients who underwent one-day rest and stress MPI studies on the GE Discovery 670 Pro SPECT/CT system[13]. For each virtual patient in the trial population, CTLESS was applied to the photopeak and scatter projections generated by the GE, Philips, and Siemens scanners to estimate three scanner-specific attenuation maps. Photopeak projections for each scanner were then reconstructed using an ordered-subsets expectation maximization (OSEM)-based approach with the corresponding CTLESS-estimated attenuation map for AC[48]. The reconstruction was implemented using CASToR[46], with 8 iterations and 6 subsets. This reconstruction approach compensated for the major image-degrading processes in SPECT, including the attenuation of photons, the collimator-detector and geometric response and photon noise. CTAC-derived activity maps were reconstructed using the same OSEM-based approach but with AC performed using CT-derived attenuation maps. NAC-derived activity maps were obtained using the same OSEM-based approach without AC. SPECT reconstructions were visually reviewed by a nuclear-medicine physician with multiple years of experience in reading MPI SPECT images.

## *2.5 Task-specific Information Extraction*

The reconstructed activity maps had a size of $64 \times 64 \times 64$ with a voxel size of 0.68 cm. Following the clinical protocol, reconstructed activity maps were reoriented into short-axis and filtered using a Butterworth filter with an order of 5 and a cutoff frequency of 0.44 cycles per cm.

We objectively evaluated the performance of AC methods on the task of perfusion defect detection using a model observer study. In this study, the defect location was known, whereas defect extent, defect severity, and anatomical background varied across samples. Previous MPI SPECT studies have shown that, for detection tasks involving similar defect types, a channelized Hotelling observer (CHO) with rotationally symmetric frequency (RSF) channels can emulate human-observer performance[38,39]. Thus, we used this anthropomorphic model observer with four RSF channels. Following previous studies[38,39], the start frequency and width of the first channel were both set to 0.046 cycles per cm with a one-octave bandwidth. Subsequent channels were placed adjacent to the previous one, with the start frequency and channel width doubling to maintain an octave bandwidth.

To apply this CHO, we extracted a $32 \times 32$ region (21.76 cm $\times$ 21.76 cm) from the middle 2-dimensional slice of the short-axis images, with the defect centroid positioned at the center of the extracted region. This region was chosen to be large enough to include both left and right ventricles[49,50], including those with pathological cardiac enlargement[51,52]. Using a leave-one-out strategy at the sample level, test statistics were calculated for each defect-present and defect-absent sample. Based on these test statistics, we plotted ROC curves using the LABROC4 program[53,54].

## *2.6 Figures of merit and statistical analysis*

### *2.6.1 Primary objective*

For the primary objective of assessing the inter-scanner generalizability of CTLESS on cardiac perfusion defect detection, we calculated the area under the ROC curve (AUC) with 95% confidence intervals (CIs) for CTAC, CTLESS, and NAC using a non-parametric strategy that accounts for the correlated nature of the data[55,56]. This method extends nonparametric ROC analysis to accommodate multiple observations from the same patient when estimating AUC uncertainty. For each SPECT scanner, we conducted a non-inferiority test using AUC as the performance metric to investigate whether CTLESS was not inferior to CTAC on the defect-detection task for that scanner[57]. The non-inferiority margin was defined as 5% of the CTAC-based AUC in consultation with our nuclear-medicine physician collaborators and assuming a moderate observer variability[58].

For all statistical tests in ISIT-GEN, a p-value $< 0.05$ was used to infer statistical significance. To account for multiple hypothesis testing, Bonferroni correction was applied.

### *2.6.2 Secondary objectives*

For the secondary objectives, we first evaluated the interchangeability of CTLESS to CTAC across three scanners at the patient level, using a strategy based on the individual equivalence index[59]. The main idea of this index is to compare two types of disagreement, namely disagreement between CTLESS and CTAC across scanners vs. that between CTAC results from different scanners.

Denote the defect-detection decision obtained from the CTAC image for subject $i$ on scanner $k$ by $Y_{ik}$, where the decision indicates whether a defect is present or absent. Similarly, denote the corresponding defect-detection decision obtained from the CTLESS image for the same subject on the same scanner by $Y'_{ik}$. The individual equivalence index is defined as

$$\hat{\gamma}_p = Prob\left(Y_{ik} \neq Y'_{ik'}\right) - Prob(Y_{ik} \neq Y_{ik'}), \tag{1}$$

where $Prob(Y_{ik} \neq Y'_{ik'})$ denotes the probability that CTAC and CTLESS give different defect-detection decisions for the same subject across scanners, and $Prob(Y_{ik} \neq Y_{ik'})$ denotes the probability that CTAC gives different defect-detection decisions for the same subject when imaged on two different scanners. Thus, the index $\hat{\gamma}_p$ measures the additional patient-level disagreement introduced by replacing CTAC with CTLESS, relative to the disagreement already observed when CTAC is applied across different scanners.

Next, denote the test statistics for the anthropomorphic model observer obtained by CTAC and CTLESS for subject $i$ on scanner $k$ by $t_{ik}$ and $t'_{ik}$, respectively. Because the test statistics were approximately normally distributed, they were normalized to a standard normal distribution separately for each AC method and scanner. A binary indicator of the existence of a perfusion defect was derived by recording the test statistics below a threshold $T$ as present and those equal to or above $T$ as absent. By varying the threshold $T$, we generated an increased-disagreement ($\hat{\gamma}_p$)-to-threshold ($T$) curve, quantifying the interchangeability of CTLESS with CTAC on the defect-detection task across scanners. The interchangeability of CTLESS with CTAC was compared with that of NAC with CTAC. In addition, disagreement-to-threshold curves were generated to further characterize patient-level differences between CTLESS and CTAC across scanners. 95% CIs were calculated using a Bootstrap-based approach[60].

Further, for each scanner, we calculated the optimal cut-point on the ROC curve, defined as the point that maximized the Youden’s index, for each of the AC methods considered[61]. Based on this cut-point, sensitivity and specificity were calculated for each AC method. McNemar’s test was then used to assess statistical differences between AC methods for sensitivity and specificity[62]. Finally, we computed the visual fidelity between images yielded by CTLESS and those from CTAC, as well as between images yielded by NAC and CTAC, quantified using the root mean square error (RMSE) and structural similarity index metric (SSIM). Statistical significance was assessed using a Bootstrap-based approach[60].

# 3 Results

## *3.1 ISIT-GEN virtual trial population*

The ISIT-GEN trial generated a virtual trial population that enabled controlled task-based assessment of inter-scanner generalizability. The characteristics of the virtual patients in the ISIT-GEN cohort are shown in Fig. 3a. The cohort included a total of 266 virtual patients, from which $N = 3537$ defect-present samples with synthetic cardiac perfusion defects and $N = 3645$ normal samples without defects were generated. Each sample was scanned using three different SPECT scanners. The cohort captured clinically relevant anatomical variability, including variation in patient body habitus and heart position. Fig. 3b shows the activity distribution, attenuation map, SPECT emission data, and reconstructed image without AC for a representative example.

**(a)**

| Sample category | Defect-present | |
|---|---|---|
| Number of patients | 131 | |
| Sex[a] | 53 females (40.5%) | |
| Cardiac defect | Number of defect types | 27 |
| | Defect extent[b] | 30, 45, and 60 degrees |
| | Defect severity[c] | 25%, 33%, and 50% |
| | Defect location[d] | Anterior, inferior, and lateral |
| **Sample category** | **Defect-absent** | |
| Number of patients | 135 | |
| Sex[a] | 51 females (37.8%) | |

[a]Percentage of female patients. [b]Defects extend (in degrees) around the LV wall. [c]Defects have less activity (in percentage) than the normal myocardium. [d]Defects at walls of the LV.

**(b)** **Patient ID: 02943705**

Sex: Female
Defect type:
Severity: 50%
Extent: 60 degrees
Location: Anterior

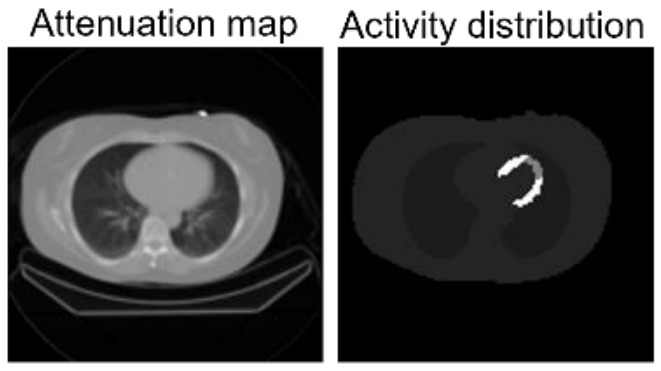

| Region | Activity ratio to heart |
|---|---|
| Liver | 0.45 |
| Lung | 0.11 |
| Background | 0.13 |

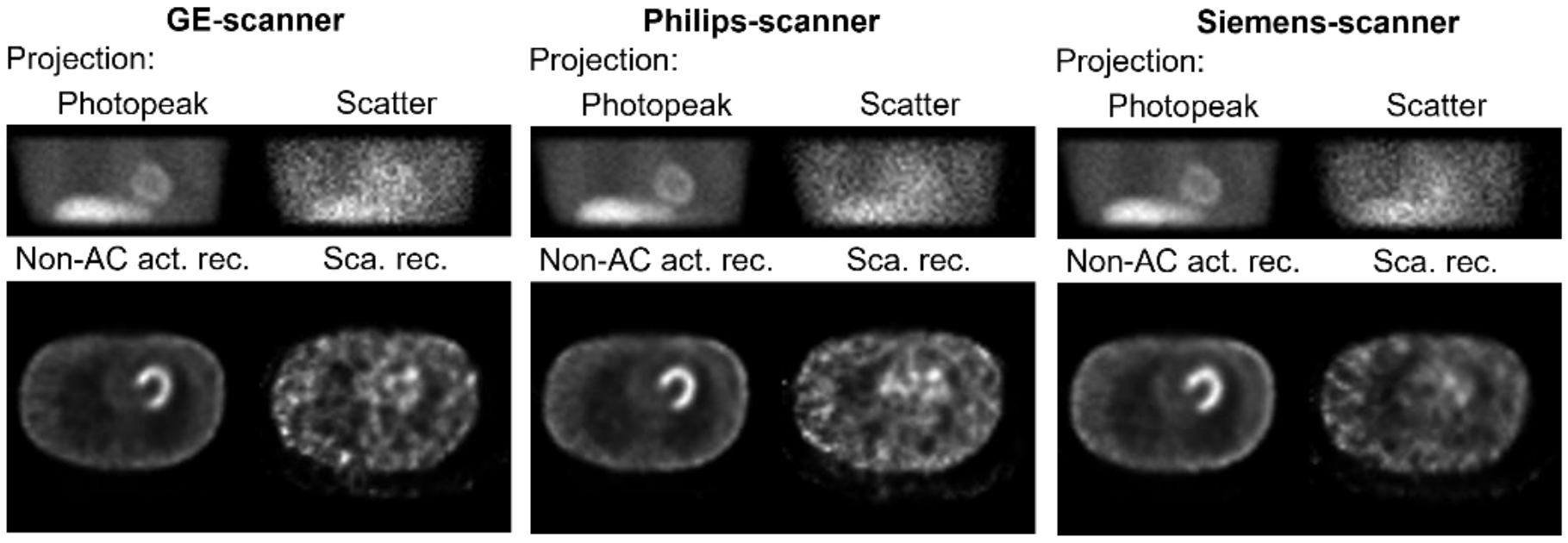

Non-AC act. rec.: Non-AC activity reconstruction. Sca. rec.: Scatter-window reconstruction.

**Figure 3.** (a) The characteristics of the patients in ISIT-GEN cohort. (b) The activity distribution, attenuation map, SPECT emission data, and non-AC reconstructed images in photopeak and scatter windows for a representative example.

## *3.2 Task-based assessment of inter-scanner generalizability*

Fig. 4a shows the ROC curves obtained with CTLESS, CTAC, and NAC for the defect-detection task. Across all three SPECT scanners, the ROC curves for CTLESS were consistently close to those for CTAC and higher than those for NAC. Similarly, the AUC values obtained with CTLESS were comparable to those obtained with CTAC and were significantly higher than those obtained with NAC across all three scanners ($p < 0.05$; Fig.

4b). In the non-inferiority tests as shown in Fig. 4c, the lower limits of the confidence intervals for the AUC differences between CTLESS and CTAC remained within the predefined non-inferiority margin across all three scanners. Thus, CTLESS was statistically non-inferior to CTAC on the cardiac perfusion defect-detection task across all three considered SPECT systems[57].

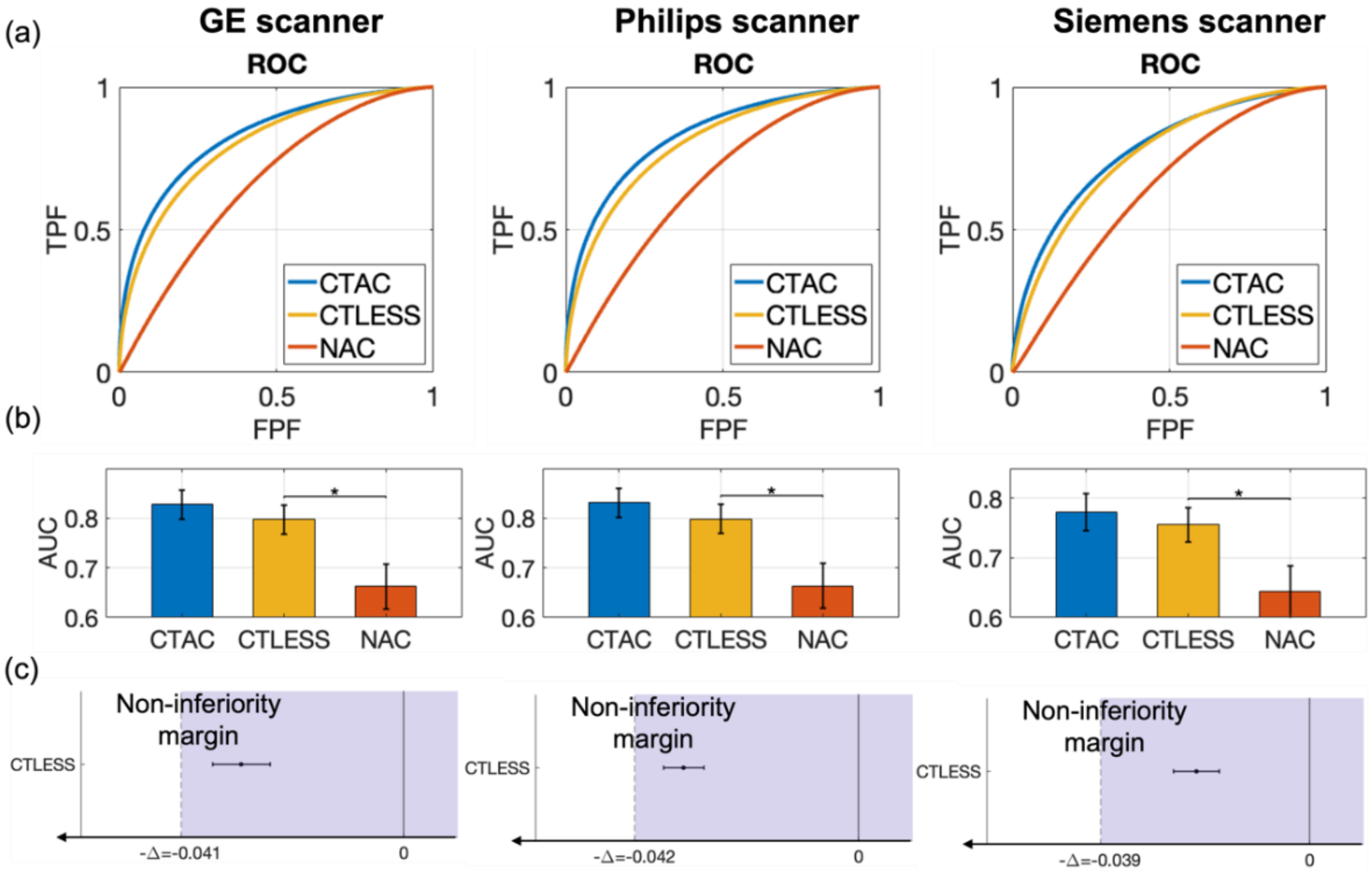

**Figure 4.** (a) ROC curves obtained by considered AC methods. (b) AUC values yielded by AC methods, and (c) non-inferiority tests between CTLESS and CTAC methods, across three SPECT scanners.

## *3.3 Patient-level interchangeability*

Fig. 5a shows the increased-disagreement-to-threshold curves for CTLESS and NAC relative to CTAC. Replacing CTAC with CTLESS introduced a maximum increase of 7.0% in patient-level disagreement on the defect-detection task across the three scanners (95% CI: 6.2%-7.7%). This increase was significantly smaller than that observed when CTAC was replaced with NAC. Importantly, this increased disagreement should be interpreted relative to the existing 9.4% disagreement observed when CTAC was applied across the three scanners. The disagreement-to-threshold curves in Fig. 5b further show that CTLESS yielded a total disagreement of 15.5% across scanners (95% CI: 14.2%–16.8%), whereas NAC yielded a substantially higher total disagreement of 34.3% (95% CI: 32.8%–35.8%).

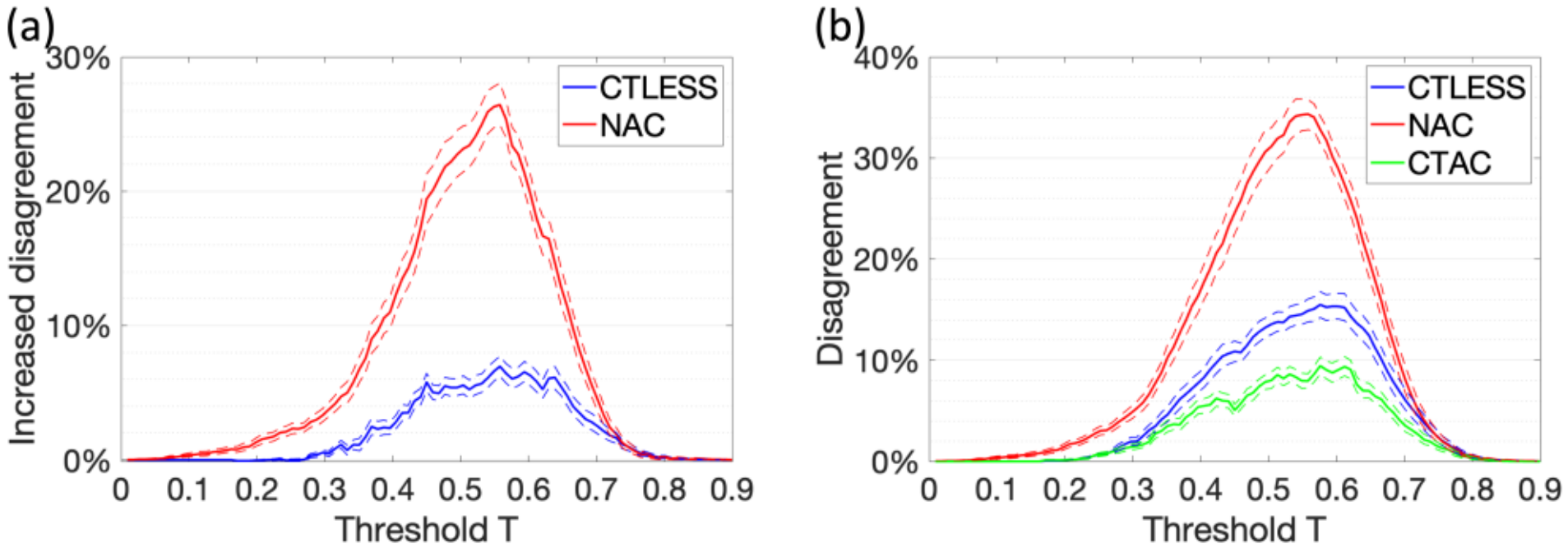

**Figure 5**. (a) The increased-disagreement-to-threshold curves and (b) the disagreement-to-threshold curves obtained for the CTAC, CTLESS, and NAC methods.

## *3.4 Sensitivity and Specificity*

Fig. 6 shows the optimal operating points yielded by CTAC, CTLESS, and NAC on the ROC curves, as determined by maximizing Youden’s index. The corresponding sensitivity and specificity values, along with 95% CIs, are summarized in Table 2. Across all three SPECT scanners, the optimal operating points for CTLESS were closely aligned with those for CTAC, resulting in similar sensitivity and specificity for the two methods. These results support the primary AUC findings by showing that CTLESS yielded similar defect-detection performance relative to CTAC at representative operating points. In addition, CTLESS yielded significantly higher specificity than NAC at the optimal operating points across all three SPECT scanners ($p < 0.05$).

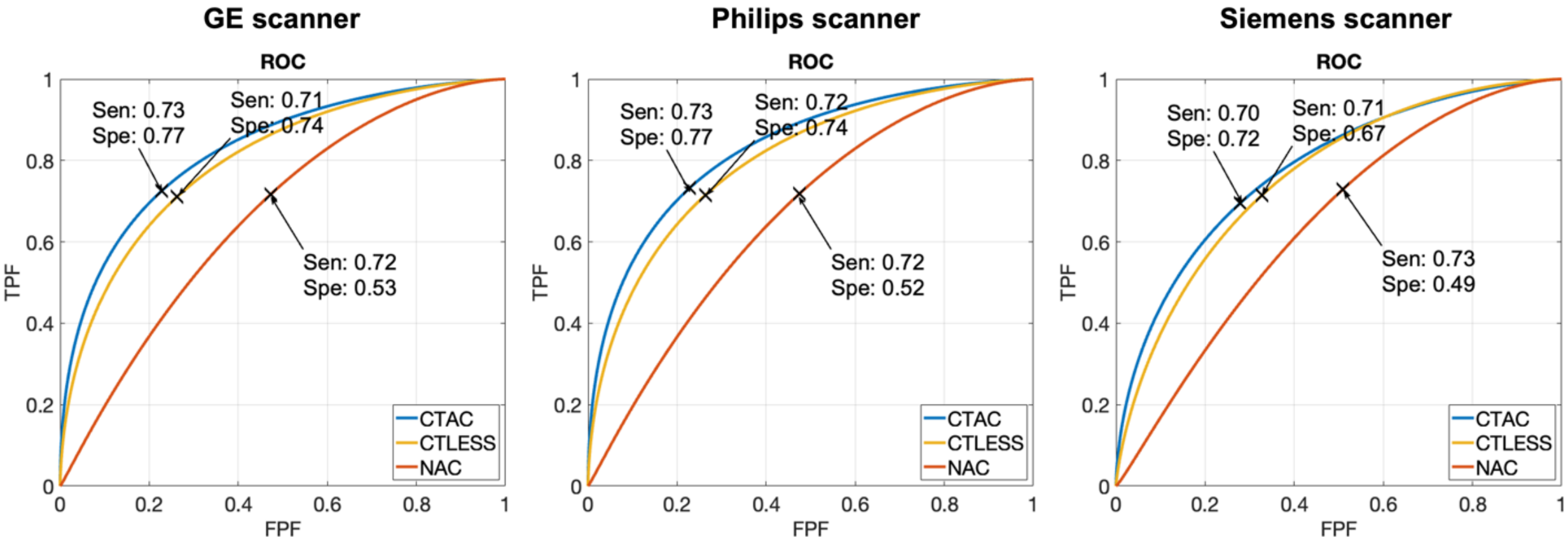

**Figure 6.** Optimal cut-points on the ROC curves (indicated by black crossed marks) obtained by considered AC methods across three SPECT scanners. The sensitivity (Sen) and specificity (Spe) calculated based on the optimal cut-point are also provided.

**Table 2**. Sensitivity and specificity at the optimal cut-points on the ROC curves (determined by Youden index) yielded by considered AC methods across three SPECT scanners.

| | CTAC | | | CTLESS | | | NAC | | |
| --- | --- | --- | --- | --- | --- | --- | --- | --- | --- |
| | GE | Philips | Siemens | GE | Philips | Siemens | GE | Philips | Siemens |
| **Sensitivity** | 0.73 [0.71, 0.74] | 0.73 [0.72, 0.75] | 0.70 [0.68, 0.71] | 0.71 [0.69, 0.73] | 0.72 [0.69, 0.73] | 0.71 [0.70, 0.73] | 0.72 [0.70, 0.73] | 0.72 [0.71, 0.74] | 0.73 [0.71, 0.75] |
| **Specificity** | 0.77 [0.75, 0.78] | 0.77 [0.76, 0.79] | 0.72 [0.70, 0.74] | 0.74 [0.72, 0.76]* | 0.74 [0.72, 0.75]* | 0.67 [0.66, 0.70]* | 0.53 [0.52, 0.55] | 0.52 [0.52, 0.54] | 0.49 [0.48, 0.51] |

Asterisks (*) indicate CTLESS yielded significantly better performance than NAC.

### *3.5 Evaluation on fidelity-based FoMs*

Fig. 7 compares the RMSE and SSIM between images yielded by CTLESS and NAC. We observed that the CTLESS method significantly outperformed the NAC method across three SPECT scanners ($p<0.05$).

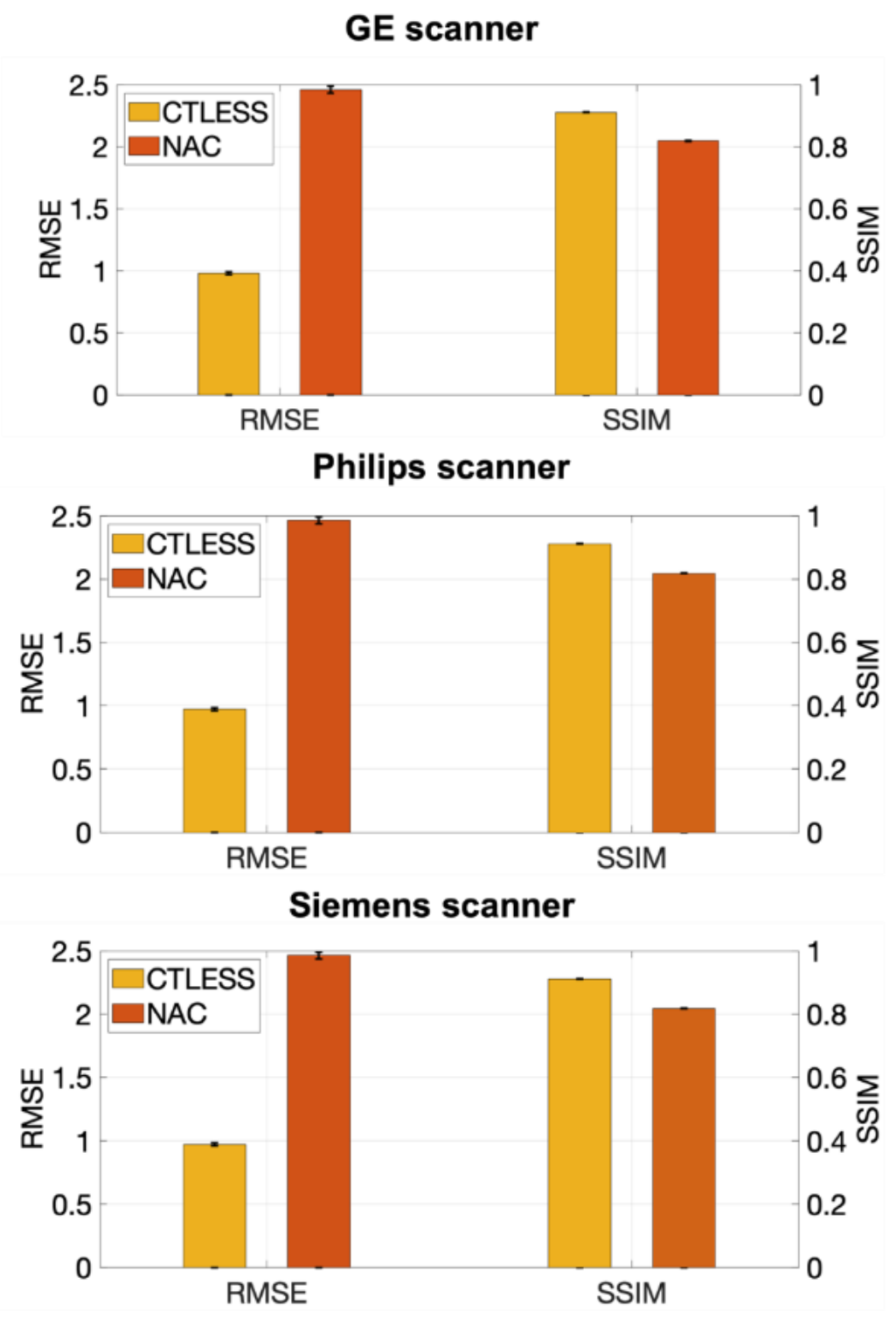

**Figure 7.** RMSE and SSIM obtained using the CTLESS and NAC methods across the three SPECT scanners.

## 4 Discussion

Evaluation of the generalizability of DL-based medical imaging methods is important for their development, translation, and clinical application. With heterogeneous data distribution, the reliability and robustness of DL-based medical imaging methods can be compromised due to previous unseen and out-of-distribution samples. In this study, we conducted a VIT, namely ISIT-GEN, to assess the inter-scanner generalizability of a recently proposed

CTLESS method across SPECT scanner from three different vendors, with performance evaluated on the clinically relevant task of perfusion defect-detection.

The results of ISIT-GEN demonstrated that CTLESS generalized well across the three simulated SPECT systems from different vendors. As shown in Fig. 4a, the ROC curves obtained with CTLESS were consistently close to those obtained with CTAC across all scanners and were higher than those obtained with NAC. Consistent with this observation, the AUC values yielded by CTLESS were comparable to those yielded by CTAC and were significantly higher than those yielded by NAC (Fig. 4b). In the non-inferiority analysis (Fig. 4c), CTLESS was statistically non-inferior to CTAC across all three SPECT scanners. Together, these findings indicate that CTLESS maintained cardiac perfusion defect-detection performance across vendor-specific SPECT systems and suggest that the method is robust to the considered scanner-dependent differences.

In addition to defect-detection accuracy, we assessed the patient-level interchangeability of CTLESS with CTAC across scanners. This analysis is important because two methods with similar population-level accuracies may still yield different decisions for individual patients. As shown in Fig. 5, replacing CTAC with CTLESS introduced only a modest increase in patient-level disagreement across scanners, and this increase was substantially lower than that observed when CTAC was replaced with NAC. These findings suggest that CTLESS not only yields similar overall defect-detection performance relative to CTAC but also yields patient-level decisions that are more consistent with CTAC than those obtained with NAC. This result is particularly relevant for potential clinical use, where consistency of patient-level interpretation is an important consideration.

We also evaluated sensitivity and specificity at the optimal operating points on the ROC curves, determined by maximizing Youden’s index. Although the AUC provides a useful summary measure of detection performance, it may not fully reflect the performance of an imaging method at clinically relevant decision thresholds. In MPI SPECT interpretation, defect detection is effectively performed at implicit thresholds used by physicians or cardiologists, although these thresholds may vary across readers and clinical settings. In ISIT-GEN, the Youden-index-based operating point provided a standardized way to compare methods at representative decision thresholds. The optimal operating points for CTLESS were closely aligned with those for CTAC across all three scanners, resulting in similar sensitivity and specificity. In contrast, NAC yielded significantly lower specificity than CTLESS and CTAC, while sensitivity was similar. This observation is consistent with prior MPI SPECT studies showing that NAC is more susceptible to attenuation artifacts, which can increase false-positive findings[63, 64].

A broad objective of this study was to demonstrate the use of a VIT to evaluate inter-scanner generalizability of a DL-based medical imaging method. There is an important need for task-based evaluation of generalizability across variations in scanners, image-acquisition and image-reconstruction protocols, across a range of medical imaging modalities[16,20,21]. Conducting clinical studies for such assessment studies would, as mentioned in Introduction, be very challenging. Our study motivates the use of VITs to assess this generalizability in ways that are rigorous, cost effective, and practical.

There are some limitations in this study given that this was a VIT-based evaluation. First, defect-detection performance was assessed using an anthropomorphic model observer. Although this observer has been validated in prior MPI SPECT studies, it does not fully capture the variability of human readers. This study motivates further evaluation of CTLESS with experienced physician readers. Initial findings in this direction have been promising[65]. Second, the defects used in ISIT-GEN were synthetically inserted. This design provided known ground truth and enabled controlled variation of defect location, extent, and severity, but real perfusion defects may exhibit more complex spatial patterns and physiological characteristics. Future evaluations using clinical cases with real defects, potentially supported by reference standards such as clinical follow-up or cardiac catheterization, would provide complementary evidence. Third, although clinically relevant activity distributions were assigned to LV wall, liver, and lungs, those in gastric and transverse-colon regions, which can be relevant to myocardial perfusion imaging, were modeled only to the extent represented by the background compartment.

Additionally, while CTLESS does not require CT input during application, CT variability can affect the CT-derived maps used for reference comparisons. Such CT variability was not fully evaluated in ISIT-GEN because the same patient-specific CT-derived reference map was used across the three simulated SPECT systems. Besides, the impact of CT artifacts (e.g., metal artifacts) on the results obtained in ISIT-GEN was not assessed and need further investigation. Finally, although ISIT-GEN included scanners from three vendors, the study did not consider variability in acquisition protocols, reconstruction settings, untested SPECT detectors and collimator configurations, or imaging centers. Further evaluations across these aspects will be important before broader clinical implementation.

# 5 Conclusion

A virtual imaging trial, ISIT-GEN, was conducted for assessment of the inter-scanner generalizability of an AI-based transmission-less AC method, CTLESS, for MPI SPECT on the task of cardiac perfusion defect detection, under controlled acquisition parameters, imaging protocols, and reconstruction settings. In this trial, CTLESS demonstrated statistically non-inferior performance to CTAC and significantly outperformed NAC across simulated SPECT systems from different vendors. CTLESS also showed patient-level interchangeability with CTAC and yielded sensitivity and specificity values similar to CTAC at optimal operating points. These findings support the generalizability of CTLESS across SPECT scanners from multiple vendors and motivate further evaluation in human-observer and multicenter clinical studies. By demonstrating generalizability of CTLESS through the ISIT-GEN trial, this study generated the following claim, as per the RELAINCE guidelines:

*In a virtual imaging trial, a physics and deep learning-based transmission-less AC method for MPI SPECT (CTLESS) demonstrated ability to generalize across scanners from three different vendors under controlled acquisition parameters, imaging protocols, and reconstruction settings, by yielding statistically non-inferior performance to CT-based AC on the task of cardiac perfusion defect detection, as quantified by the area under the ROC curve, for each scanner.*

Additionally, this study demonstrates the utility of VITs as a rigorous and feasible approach for assessing the generalizability of AI-based medical imaging methods across a range of imaging modalities.

# 6 Disclosures

The authors declare that there are no financial interests, commercial affiliations, or other potential conflicts of interest that could have influenced the objectivity of this research or the writing of this paper.

# 7 Code and Data Availability

The code for generating the ISIT-GEN cohort is publicly available in a GitHub repository at https://github.com/YuZitong/ISIT-GEN-cohort.git

# 8 Acknowledgments

This work was supported in part by National Institute of Biomedical Imaging and Bioengineering of National Institute of Health (NIH) under grants R01-EB031051, and R01-EB031962, Bradley-Alavi Student Fellowship from the Education and Research Foundation for Nuclear Medicine and Molecular Imaging (ERF) of the SNMMI, and the National Science Foundation (NSF) CAREER Award 2239707. During the preparation of this paper, the authors used OpenAI ChatGPT for language editing, including checking typographical and grammatical errors and improving clarity. All AI-assisted edits were reviewed and verified by the authors. The authors take full responsibility for the content of this article.

## Figure Captions:

Fig. 1. A schematic overview of the ISIT-GEN trial design. Images of SPECT systems provided courtesy of GE HealthCare (https://www.gehealthcare.com), Philips Healthcare (https://www.medical.philips.com), and Siemens Healthineers (https://www.siemens-healthineers.com).

Fig. 2. Virtual patient generation procedure.

Fig. 3. (a) The characteristics of the patients in ISIT-GEN cohort. (b) The activity distribution, attenuation map, SPECT emission data, and non-AC reconstructed images in photopeak and scatter windows for a representative example.

Fig. 4. (a) ROC curves obtained by considered AC methods. (b) AUC values yielded by AC methods, and (c) non-inferiority tests between CTLESS and CTAC methods, across three SPECT scanners.

Fig. 5. (a) The increased-disagreement-to-threshold curves and (b) the disagreement-to-threshold curves obtained for the CTAC, CTLESS, and NAC methods.

Fig. 6. Optimal cut-points on the ROC curves (indicated by black crossed marks) obtained by considered AC methods across three SPECT scanners. The sensitivity (Sen) and specificity (Spe) calculated based on the optimal cut-point are also provided.

Fig. 7 RMSE and SSIM obtained using the CTLESS and NAC methods across the three SPECT scanners.